\documentclass[aps,pra,superscriptaddress,amsmath,amssymb]{revtex4-2}
\usepackage[utf8]{inputenc}
\usepackage{bm}
\usepackage{hyperref}
\usepackage{graphicx}

\begin{document}
	
	\title{Vector-Correction-Induced Conical Singularity in an Optical Fiber}
	
	\author{S. I. Pavlik}
	\email{sipavlik@yahoo.com}
	\affiliation{Independent Researcher, Zaporizhzhia 69104, Ukraine}
	
	\date{\today}
	
	\begin{abstract}
		Curved-space effects in optics are usually created by bending waveguides or shaping their cross sections. Here we show that an effective conical singularity can be generated in a straight cylindrical fiber with a flat cross section. It originates from the vector term in Maxwell's equations. We consider the weakly guiding regime for a radial refractive-index profile with a small logarithmic correction truncated near the axis. The gradient term then takes a scaling form identical to the centrifugal term of the Laplace operator on a cone. This effective geometry is polarization selective. Azimuthally polarized waves propagate as in flat space, whereas modes with a radial component experience the cone. The sign of the correction sets either an angle deficit or an angle excess. A refractive index decreasing away from the axis produces an angle excess and draws the field toward the center. A central dip yields an angle deficit and shifts the field toward the core boundary. The physical field remains finite and regular on the axis. A reference step-index model is solved exactly, and the logarithmic contribution to the scalar potential is treated perturbatively. The resulting polarization splitting provides a way to stabilize vector beams, separate mode cutoff thresholds, and control light localization without altering the outer geometry of the fiber.
	\end{abstract}
			
	\maketitle
	
	\section{Introduction}
	
	Light propagation in curved two-dimensional spaces and media with an effective metric provides a way to simulate geometric effects in laboratory optical systems~\cite{Batz2008,Leonhardt2006}. A special place among such geometries is occupied by two-dimensional conical spaces with a singularity at the apex, which are locally flat everywhere away from the origin yet exhibit a deficit or excess of the total angle and require specifying a physical boundary condition at the singular point~\cite{Cheeger1983,Kay1991}.
	
	Traditionally, optical analogs of curved and conical geometries are realized either by physically curving the waveguiding surface~\cite{Batz2008} or within transformation optics using matched anisotropic permittivity and permeability tensors~\cite{Leonhardt2006}, where the metric enters the principal wave operator directly. At the same time, in cylindrical graded-index fibers with a locally isotropic refractive index $n(r)$, the baseline description relies on the weakly guiding approximation~\cite{Gloge1971,SnyderLove}, while retaining the vector nature of the field introduces the gradient term $\nabla(\mathbf{E}\cdot\nabla\ln n^2)$ responsible for spin--orbit interaction of light and polarization splitting of modes~\cite{Liberman1992,Bliokh2015}. For smooth profiles---in particular, the parabolic waveguide, whose vector mode structure is governed by a regular oscillator algebra~\cite{Pavlik2026}---this contribution does not spoil the regularity of the operator on the axis.
	
	In this work, we show that an effective conical singularity in the cross section of a straight cylindrical fiber can be realized in a locally \emph{isotropic}, nonmagnetic medium with flat geometry solely through the vector gradient term in Maxwell's equations. In the weakly guiding regime, a small radial logarithmic correction to a constant value of $n^2(r)$ (regularized near the axis) preserves the scaling form of the vector term and produces a centrifugal contribution of the $1/r^2$ type. The resulting metric is polarization selective: azimuthally polarized modes ($\mathrm{TE}_{0n}$) propagate as in flat space, whereas radially polarized modes ($\mathrm{TM}_{0n}$) obey the radial equation on a cone with an angle deficit or excess depending on the sign of the logarithmic correction. For hybrid modes with nonzero azimuthal number, spin--orbit coupling splits the near-axis power-law exponents into an unperturbed branch and a deformed branch. In the remainder of the paper, we use the Friedrichs extension to establish the regularity of the physical field on the axis, obtain exact Bessel solutions for a reference step-index model, and evaluate the perturbative shift of the propagation constant due to the logarithmic term.

	\section{Vector Wave Equation and Logarithmic Profile}
	
	Consider a monochromatic electromagnetic wave with time dependence $\exp(-i\omega t)$ propagating along the $z$ axis of a cylindrical graded-index fiber with dielectric permittivity $\varepsilon(r) = n^2(r)$. Maxwell's equations together with the divergence condition $\nabla \cdot (n^2 \mathbf{E}) = 0$ yield the exact vector wave equation~\cite{SnyderLove}
	\begin{equation}
		\nabla^2 \mathbf{E} + k^2 n^2(r)\mathbf{E} + \nabla\left( \mathbf{E} \cdot \nabla \ln n^2(r) \right) = 0,
		\label{eq:maxwell_vec}
	\end{equation}
	where $k = \omega / c$. Introducing dimensionless transverse coordinates $(x, y)$ (and the corresponding radius $r$) normalized to the characteristic core radius $\rho$, and separating the longitudinal dependence $\mathbf{E}_\perp(x,y,z) = \mathbf{e}_\perp(x,y)e^{i\beta z}$, we obtain the equation for the transverse electric field:
	\begin{equation}
		\nabla_\perp^2 \mathbf{e}_\perp + \left[ \rho^2 k^2 n^2(r) - \rho^2 \beta^2 \right]\mathbf{e}_\perp + \nabla_\perp\left( \mathbf{e}_\perp \cdot \nabla_\perp \ln n^2(r) \right) = 0.
		\label{eq:transverse_vec}
	\end{equation}
	
	Because the fiber is uniform along the $z$ axis, the gradient $\nabla \ln n^2(r)$ lies strictly in the transverse plane; consequently, Eq.~(\ref{eq:transverse_vec}) for $\mathbf{e}_\perp$ is exact and does not contain the longitudinal component $E_z(x,y,z) = e_z(x,y)e^{i\beta z}$. The longitudinal component itself is uniquely recovered from the transverse field via $\nabla \cdot (n^2 \mathbf{E}) = 0$:
	\begin{equation}
		i\rho\beta\, e_z = -\nabla_\perp \cdot \mathbf{e}_\perp - \mathbf{e}_\perp \cdot \nabla_\perp \ln n^2(r).
		\label{eq:longitudinal_field}
	\end{equation}
	In particular, for axially symmetric $\mathrm{TE}_{0n}$ modes with a purely azimuthal field, the right-hand side of Eq.~(\ref{eq:longitudinal_field}) vanishes identically ($e_z = 0$), whereas for $\mathrm{TM}_{0n}$ modes the longitudinal field is nonzero and receives a direct contribution from the radial refractive-index gradient.
	
	For the vector term $\nabla_\perp(\mathbf{e}_\perp \cdot \nabla_\perp \ln n^2)$ to generate a scaling singularity strictly of the $1/r^2$ form, characteristic of the centrifugal term of the Laplace operator on a cone [see Eq.~(\ref{eq:app_laplace_beltrami}) in Appendix~\ref{app:conical_geometry}], the first derivative $(d/dr)\ln n^2(r)$ must behave as $\mathrm{const}/r$. Hence, the expansion of $\ln n^2(r)$ must contain a radial logarithmic term.
	
	In the weakly guiding regime, where the relative variation of the refractive index across the core is small~\cite{Gloge1971,SnyderLove}, we take the squared refractive-index profile to be a constant $n_0^2$ plus a small logarithmic correction:
	\begin{equation}
		n^2(r) = n_0^2 \left( 1 + 2\gamma \ln r \right), \qquad 0 < |\gamma| \ll 1, \qquad r_c \le r \le 1,
		\label{eq:profile_weak}
	\end{equation}
	where the real parameter $\gamma$ may be either positive or negative, and $r_c$ ($0 < r_c \ll 1$, $2|\gamma|\,|\ln r_c| \ll 1$) is a small dimensionless cutoff parameter that removes the logarithmic divergence as $r \to 0$ and ensures positivity of $n^2(r)$. The case $\gamma < 0$ in Eq.~(\ref{eq:profile_weak}) corresponds to a conventional waveguide in which the refractive index decreases from the axis toward the periphery ($n(r) > n_0$ for $r_c \le r < 1$), whereas $\gamma > 0$ describes a profile with a central refractive-index dip increasing toward the core boundary ($n(r) < n_0$). These two branches differ in their mode-confinement conditions: for $\gamma > 0$ and continuous matching to the cladding $n_{\mathrm{cl}} = n_0$, no guided modes exist, and confinement requires a downward index step $n_{\mathrm{cl}} < n_0$, which shifts the field into an annular region near $r = 1$. For $\gamma < 0$, the elevated refractive index near the axis favors confinement of modes peaked near the center, while the local derivative of the profile ($\propto \gamma/r$) grows near $r = r_c$.
	
	As in the classical infinite parabolic-index model (whose vector and algebraic mode structure is analyzed in Ref.~\cite{Pavlik2026}), Eq.~(\ref{eq:profile_weak}) is an analytical idealization valid over the mode-confinement region provided $n(r) \approx n_0$. For $|\gamma| \ll 1$, the quantity $2|\gamma|\,|\ln r|$ remains much smaller than unity throughout the working region of the core, so $n(r) \approx n_0 > 0$ never vanishes, and the formal singularity of the logarithm appears only at an exponentially small distance from the axis, $r \lesssim \exp(-1/(2|\gamma|))$ (removed by the cutoff $r_c$). This idealization operates differently for the two signs of $\gamma$: for $\gamma < 0$, the refractive index decreases with increasing $r$ (vanishing only at the exponentially large distance $r \gtrsim \exp(1/(2|\gamma|))$), so the field remains confined near the core $r \lesssim 1$, where $n(r) \approx n_0$ holds self-consistently; for $\gamma > 0$, the outward growth of $n(r)$ pushes the field to larger $r$, where the weakly guiding approximation breaks down sooner.
	
	Expanding $\ln n^2(r)$ to first order in the small parameter $|\gamma| \ll 1$ gives
	\begin{equation}
		\ln n^2(r) = \ln n_0^2 + \ln\left(1 + 2\gamma\ln r\right) \approx \ln n_0^2 + 2\gamma \ln r,
		\label{eq:ln_n_expansion}
	\end{equation}
	so that the gradient vector function takes a pure scaling form:
	\begin{equation}
		\nabla_\perp \ln n^2(r) \approx \frac{1}{n_0^2}\nabla_\perp n^2(r) = \frac{2\gamma}{r}\hat{\mathbf{r}},
		\label{eq:grad_ln_n}
	\end{equation}
	where $\hat{\mathbf{r}}$ is the radial unit vector of polar coordinates $(r, \phi)$ in the flat fiber cross section.
			
	\section{Polarization Splitting and Induced Conical Metric}
	
	We expand the transverse field in the local polar basis $(\hat{\mathbf{r}}, \hat{\boldsymbol{\phi}})$ for a fixed azimuthal number $m \in \mathbb{Z}$:
	\begin{equation}
		\mathbf{e}_\perp(r, \phi) = \left[ e_r(r)\hat{\mathbf{r}} + e_\phi(r)\hat{\boldsymbol{\phi}} \right] e^{im\phi}.
		\label{eq:polar_ansatz}
	\end{equation}
	Substituting Eqs.~(\ref{eq:grad_ln_n}) and~(\ref{eq:polar_ansatz}) into the vector correction (see Appendix~\ref{app:polar_derivations} for the detailed derivation), we find
	\begin{equation}
		\nabla_\perp \left( \mathbf{e}_\perp \cdot \nabla_\perp \ln n^2 \right) = 2\gamma \left[ \frac{d}{dr}\left(\frac{e_r}{r}\right) \hat{\mathbf{r}} + \frac{im}{r^2} e_r \hat{\boldsymbol{\phi}} \right] e^{im\phi}.
		\label{eq:vec_term_polar}
	\end{equation}
	The key feature of Eq.~(\ref{eq:vec_term_polar}) is that the vector contribution depends solely on the radial component $e_r$ and vanishes identically for purely azimuthal fields.
	
	\subsection{Axially Symmetric Modes (\texorpdfstring{$m = 0$}{m = 0}): Angle Deficit and Excess}
	
	For $m = 0$, the coupled equations for $e_r$ and $e_\phi$ decouple completely into independent $\mathrm{TE}$ and $\mathrm{TM}$ modes (see Appendix~\ref{app:polar_derivations}).
	
	For \emph{$\mathrm{TE}_{0n}$ modes} ($e_r = 0$, $e_\phi \neq 0$), the vector correction vanishes identically by Eqs.~(\ref{eq:app_grad_r})--(\ref{eq:app_grad_phi}), and the equation for $e_\phi(r)$ reduces to the standard radial equation in flat space:
	\begin{equation}
		\frac{d^2 e_\phi}{dr^2} + \frac{1}{r}\frac{d e_\phi}{dr} - \frac{1}{r^2}e_\phi + W(r)e_\phi = 0,
		\label{eq:TE_mode}
	\end{equation}
	where $W(r) = \rho^2 [k^2 n^2(r) - \beta^2]$. Thus, azimuthally polarized waves do not experience the conical singularity and propagate in an effective flat space ($\alpha = 1$).
	
	For \emph{$\mathrm{TM}_{0n}$ modes} ($e_\phi = 0$, $e_r \neq 0$), retaining the radial term~(\ref{eq:app_grad_r}) gives
	\begin{equation}
		\frac{d^2 e_r}{dr^2} + \frac{1 + 2\gamma}{r}\frac{d e_r}{dr} - \frac{1 + 2\gamma}{r^2}e_r + W(r) e_r = 0.
		\label{eq:TM_raw}
	\end{equation}
	Applying the amplitude rescaling $e_r(r) = r^{-\gamma} \tilde{e}_r(r)$, which eliminates the $2\gamma/r$ first-derivative term, brings Eq.~(\ref{eq:TM_raw}) to the canonical form of a two-dimensional radial Laplacian:
	\begin{equation}
		\frac{d^2 \tilde{e}_r}{dr^2} + \frac{1}{r}\frac{d \tilde{e}_r}{dr} - \frac{(1 + \gamma)^2}{r^2}\tilde{e}_r + W(r) \tilde{e}_r = 0.
		\label{eq:TM_cone}
	\end{equation}
	
	Comparing Eq.~(\ref{eq:TM_cone}) with the Laplace--Beltrami operator~(\ref{eq:app_laplace_beltrami}) on a two-dimensional cone with metric~(\ref{eq:app_cone_metric}) (see Appendix~\ref{app:conical_geometry}) for a unit effective angular harmonic, we see that the $\mathrm{TM}$ mode in a flat fiber obeys the exact same radial equation as on a cone with angle parameter $\alpha = 1/(1 + \gamma)$, corresponding to an effective angle deficit $\delta = 2\pi(1 - \alpha) = 2\pi\gamma/(1 + \gamma) \approx 2\pi\gamma$. Both signs of $\gamma$ represent a conical singularity at $r = 0$, but with opposite topological orientation: for an outward-decreasing profile ($\gamma < 0$), we have $\alpha > 1$ and $\delta < 0$, corresponding to an \emph{angle excess} (a saddle cone with negative curvature at the apex) in which the centrifugal barrier $(1 + \gamma)^2/r^2$ is lowered and draws the radial field toward the center; conversely, for an outward-increasing profile with a central dip ($\gamma > 0$), we have $0 < \alpha < 1$ and $\delta > 0$, corresponding to a standard \emph{angle deficit} (positive curvature at the apex) that pushes the field away from the axis.
		
	\subsection{Hybrid Modes (\texorpdfstring{$m \neq 0$}{m != 0}) and Spin--Orbit Coupling}
	
	For nonzero azimuthal numbers ($m \neq 0$), the components $e_r(r)$ and $e_\phi(r)$ couple to form hybrid modes ($\mathrm{HE}_{mn}$ and $\mathrm{EH}_{mn}$). Substituting Eqs.~(\ref{eq:app_vec_laplacian}) and~(\ref{eq:vec_term_polar}) into Eq.~(\ref{eq:transverse_vec}) and collecting terms by component (see Appendix~\ref{app:matrices_assembly}), we obtain a coupled system of two differential equations for the spinor $\mathbf{u}(r) = (e_r(r), e_\phi(r))^T$:
	\begin{equation}
		\left[ \frac{d^2}{dr^2} + \frac{1}{r}\hat{A}\frac{d}{dr} - \frac{1}{r^2}\hat{B}_m + W(r)\mathbb{I} \right]\mathbf{u}(r) = 0,
		\label{eq:hybrid_matrix_eq}
	\end{equation}
	where $\mathbb{I}$ is the $2 \times 2$ identity matrix and the constant matrices $\hat{A}$ and $\hat{B}_m$ (valid for either sign of $\gamma$) are given by
	\begin{equation}
		\hat{A} = \begin{pmatrix} 1 + 2\gamma & 0 \\ 0 & 1 \end{pmatrix}, \qquad
		\hat{B}_m = \begin{pmatrix} m^2 + 1 + 2\gamma & 2im \\ -2im(1 + \gamma) & m^2 + 1 \end{pmatrix}.
		\label{eq:matrices_AB}
	\end{equation}
	
	Near the fiber axis ($r \to 0$), the derivative and $1/r^2$ terms in Eq.~(\ref{eq:hybrid_matrix_eq}) dominate over the scalar part $W(r)\mathbb{I}$. Substituting a power-law solution $\mathbf{u}(r) = r^{\nu} \mathbf{c}$ with a constant polarization vector $\mathbf{c} = (c_r, c_\phi)^T$ yields the algebraic system $\hat{M}(\nu)\mathbf{c} = 0$:
	\begin{equation}
		\begin{pmatrix} \nu^2 + 2\gamma\nu - (m^2 + 1 + 2\gamma) & -2im \\ 2im(1 + \gamma) & \nu^2 - (m^2 + 1) \end{pmatrix}
		\begin{pmatrix} c_r \\ c_\phi \end{pmatrix} = 0.
		\label{eq:indicial_matrix}
	\end{equation}
	The determinant of the matrix in Eq.~(\ref{eq:indicial_matrix}) factorizes analytically:
	\begin{equation}
		\det \hat{M}(\nu) = \left[(\nu - 1)^2 - m^2\right]\left[ (\nu + 1 + \gamma)^2 - \left(m^2 + \gamma^2\right) \right] = 0.
		\label{eq:indicial_det}
	\end{equation}
	
	Equation~(\ref{eq:indicial_det}) splits the near-axis power-law solutions into two branches. The first branch, $\nu_{1,2} = 1 \pm m$, retains the same exponents as in a flat waveguide ($\gamma = 0$), while the ratio of polarization components is modified by the index gradient. Substituting $\nu = 1 \pm m$ into the second row of Eq.~(\ref{eq:indicial_matrix}) gives $2im(1 + \gamma)c_r \pm 2m\,c_\phi = 0$, whence $c_r = \pm i(1 + \gamma)^{-1} c_\phi$ for $m \neq 0$ (the first row of Eq.~(\ref{eq:indicial_matrix}) yields the same condition). In the limit $\gamma = 0$, this reduces to $c_r = \pm i c_\phi$, corresponding to circular polarization in the transverse plane, whereas for $\gamma \neq 0$ the radial component is renormalized by $(1 + \gamma)^{-1}$ and the polarization in the local basis $(\hat{\mathbf{r}}, \hat{\boldsymbol{\phi}})$ becomes elliptical. The second branch, $\nu_{3,4} = -1 - \gamma \pm \sqrt{m^2 + \gamma^2}$, depends explicitly on $\gamma$: the uniform shift $-\gamma$ accounts for the amplitude rescaling factor, while the radicand acquires an $\mathcal{O}(\gamma^2)$ correction.
	
	In particular, for $|m| = 1$, the root $\nu = 0$ of the first branch (with the appropriate sign choice for $m = \pm 1$) yields a finite on-axis amplitude for the fundamental $\mathrm{HE}_{11}$ mode, whereas for large $|m| \gg 1$ the radical $\sqrt{m^2 + \gamma^2} \approx |m| + \gamma^2/(2|m|)$ rapidly approaches the flat-space value $|m|$ because the centrifugal barrier expels the field from the axial region. Finally, at $m = 0$, the four roots of Eq.~(\ref{eq:indicial_det}) take the values $\{+1, +1, -1, -1 - 2\gamma\}$ and separate into the pair $\{+1, -1\}$ for $\mathrm{TE}_{0n}$ modes and $\{+1, -1 - 2\gamma\}$ for $\mathrm{TM}_{0n}$ modes, in agreement with Eqs.~(\ref{eq:TE_mode}) and~(\ref{eq:TM_raw}).
	
	\section{On-Axis Boundary Conditions, Reference Step-Index Model, and Logarithmic Profile}
	
	\subsection{Field Regularity and On-Axis Boundary Conditions}
	
	The physical Hilbert norm of an electromagnetic mode governing energy transport along the fiber is square integrability with weight $n^2(r)$~\cite{SnyderLove}. In the weakly guiding regime ($n^2(r) \approx n_0^2$) and under the amplitude rescaling $e_r(r) = r^{-\gamma}\tilde{e}_r(r)$, the finite-energy condition for axially symmetric $\mathrm{TM}_{0n}$ modes reduces to square integrability of the auxiliary amplitude $\tilde{e}_r(r) \in L^2(\mathbb{R}_+, r\,dr)$ on the two-dimensional cone (up to the weak factor $r^{-2\gamma}$ in the weight function for $|\gamma| \ll 1$).
	
	Near the origin ($r \to 0$), the general solution of the radial equation~(\ref{eq:TM_cone}) is a combination of two power-law asymptotics:
	\begin{equation}
		\tilde{e}_r(r) \sim C_1 r^{\ell_{\mathrm{eff}}} + C_2 r^{-\ell_{\mathrm{eff}}},
		\label{eq:asymptotics_r0}
	\end{equation}
	where $\ell_{\mathrm{eff}} = 1 + \gamma$ for $\mathrm{TM}_{0n}$ modes (for $0 < |\gamma| \ll 1$, the quantity $1 + \gamma$ is strictly positive for both signs of $\gamma$). The integral $\int_0 |\tilde{e}_r(r)|^2 r\,dr$ converges at the lower limit for the second term if and only if $0 < \ell_{\mathrm{eff}} < 1$. For $\gamma > 0$ ($\ell_{\mathrm{eff}} = 1 + \gamma > 1$, positive angle deficit), the operator is in the \emph{limit-point regime}: the singular solution $r^{-\ell_{\mathrm{eff}}}$ is non-normalizable, so one must set $C_2 = 0$, uniquely selecting the regular asymptotic $\tilde{e}_r(r) \sim r^{1 + \gamma}$. For $\gamma < 0$ ($0 < \ell_{\mathrm{eff}} = 1 + \gamma < 1$, angle excess), the operator is in the \emph{limit-circle regime}: both solutions in Eq.~(\ref{eq:asymptotics_r0}) are square integrable near $r = 0$, and the operator admits a one-parameter family of self-adjoint extensions corresponding to a point defect on the axis~\cite{Kay1991,ReedSimon}. In the absence of a concentrated source at $r = 0$, the physical choice is the \emph{Friedrichs self-adjoint extension}, which selects the regular solution ($C_2 = 0$, $\tilde{e}_r(r) \sim r^{1 + \gamma}$) minimizing the transverse field energy [see the Dirichlet-integral finiteness criterion~(\ref{eq:app_dirichlet_form}) in Appendix~\ref{app:conical_geometry}].
	
	For hybrid modes ($m \neq 0$), the admissible near-axis exponents are determined by the roots of the indicial equation~(\ref{eq:indicial_det}): $\nu_{1,2} = 1 \pm m$ and $\nu_{3,4} = -1 - \gamma \pm \sqrt{m^2 + \gamma^2}$. For $|m| \geq 1$ and $|\gamma| \ll 1$, the finite-energy condition likewise eliminates the singular branches and retains the regular solutions (in particular, at $|m| = 1$, the root $\nu = 0$ gives a finite on-axis field for the fundamental mode).
	
	It is worth emphasizing that the noninteger exponent $\ell_{\mathrm{eff}} = 1 + \gamma$ pertains to the auxiliary amplitude $\tilde{e}_r(r)$ in the conical metric, whereas the original physical electric field in the flat fiber cross section remains completely regular on the axis. Indeed, returning to $e_r(r) = r^{-\gamma}\tilde{e}_r(r)$, we obtain $e_r(r) \sim r^{-\gamma} r^{1 + \gamma} = r$ as $r \to 0$ for $|\gamma| \ll 1$ and either sign of $\gamma$. Thus, despite the logarithmic term in the refractive-index profile, the physical radial field component $e_r(r)$ vanishes linearly on the axis (up to small higher-order logarithmic corrections $\mathcal{O}(r^3 \ln r)$ induced by the scalar potential $W(r)$), ensuring the absence of unphysical field divergences at the origin.
			
	\subsection{Reference Step-Index Model: Bessel Modes on a Cone}
	
	To separate the geometric effect of the conical singularity from the smooth influence of the logarithmic potential, we first consider a reference step-index model consisting of a core of unit dimensionless radius ($r < 1$) surrounded by a uniform cladding with refractive index $n_{\mathrm{cl}} < n_0$. Retaining the vector correction in the conical centrifugal term of Eq.~(\ref{eq:TM_cone}) while keeping only a piecewise-constant step in the scalar function $W(r)$, we set
	\begin{equation}
		W_{\mathrm{step}}(r) = \begin{cases}
			U^2 = \rho^2\left(k^2 n_0^2 - \beta^2\right), & r < 1, \\
			-Q^2 = -\rho^2\left(\beta^2 - k^2 n_{\mathrm{cl}}^2\right), & r > 1,
		\end{cases}
		\label{eq:W_step}
	\end{equation}
	with $U > 0$ and $Q > 0$ for guided modes. Inside the core ($r < 1$), Eq.~(\ref{eq:TM_cone}) becomes the exact Bessel equation on a cone with index $\ell_{\mathrm{eff}} = 1 + \gamma$:
	\begin{equation}
		\frac{d^2 \tilde{e}_r}{dr^2} + \frac{1}{r}\frac{d \tilde{e}_r}{dr} + \left( U^2 - \frac{\ell_{\mathrm{eff}}^2}{r^2} \right)\tilde{e}_r = 0.
		\label{eq:bessel_cone}
	\end{equation}
	Under the Friedrichs extension, the solution regular as $r \to 0$ is given by the Bessel function of the first kind of noninteger order,
	\begin{equation}
		\tilde{e}_r(r) = A J_{\ell_{\mathrm{eff}}}(U r), \qquad e_r(r) = A r^{-\gamma} J_{1 + \gamma}(U r), \qquad r < 1,
		\label{eq:bessel_solution}
	\end{equation}
	whereas $\mathrm{TE}_{0n}$ modes do not feel the conical singularity and are described by the integer-order Bessel function $e_\phi(r) = B J_1(U r)$. In the uniform cladding ($r > 1$), where $\nabla_\perp \ln n^2 = 0$, the decaying solution takes the form $e_r(r) = C K_1(Q r)$ for $\mathrm{TM}_{0n}$ modes (and $e_\phi(r) = D K_1(Q r)$ for $\mathrm{TE}_{0n}$ modes), where $K_1$ is the modified Bessel function of the second kind.
	
	To find the dispersion equation for $\mathrm{TM}_{0n}$ modes, we express the longitudinal field component from~(\ref{eq:longitudinal_field}) in polar coordinates at $m = 0$:
		\begin{equation}
		i\rho\beta\, e_z(r) = -\left[ \frac{d e_r}{dr} + \frac{1 + 2\gamma}{r} e_r \right], \qquad r < 1.
		\label{eq:ez_TM_core}
	\end{equation}
	Substituting~(\ref{eq:bessel_solution}) into~(\ref{eq:ez_TM_core}) and using the recurrence identity $z J_\nu'(z) + \nu J_\nu(z) = z J_{\nu - 1}(z)$ with $\nu = 1 + \gamma$, we obtain the compact expression:
	\begin{equation}
		i\rho\beta\, e_z(r) = -A U r^{-\gamma} J_{\gamma}(U r), \qquad r < 1.
		\label{eq:ez_TM_bessel}
	\end{equation}
	
	In the cladding ($r > 1$, where $\gamma = 0$), the analogous formula using $z K_1'(z) + K_1(z) = -z K_0(z)$ gives $i\rho\beta\, e_z(r) = C Q K_0(Q r)$. At the core boundary $r = 1$ (where $\ln r = 0$ in the profile~(\ref{eq:profile_weak}), so that $n^2(1^-) = n_0^2$), continuity of the normal component of the electric displacement $n^2 e_r$ and the tangential longitudinal component $e_z$ leads to the characteristic equation:
	\begin{equation}
		\frac{n_0^2}{U}\frac{J_{1 + \gamma}(U)}{J_{\gamma}(U)} = -\frac{n_{\mathrm{cl}}^2}{Q}\frac{K_1(Q)}{K_0(Q)}.
		\label{eq:TM_dispersion_step}
	\end{equation}
	
	In the limit $\gamma \to 0$, Eq.~(\ref{eq:TM_dispersion_step}) reproduces the classical dispersion equation for $\mathrm{TM}_{0n}$ modes of a step-index fiber~\cite{SnyderLove}, whereas for $\gamma \neq 0$ the noninteger index $\ell_{\mathrm{eff}} = 1 + \gamma$ shifts the zeros and root branches in proportion to the induced angle deficit $\delta \approx 2\pi\gamma$. This lifts the degeneracy with $\mathrm{TE}_{0n}$ modes, for which continuity of $e_\phi$ and $r^{-1}\partial_r(r e_\phi)$ at $r = 1$ preserves the integer-order relation $J_1(U)/[U J_0(U)] = -K_1(Q)/[Q K_0(Q)]$.
			
\begin{figure}[t]
		\centering
		\includegraphics[width=\columnwidth]{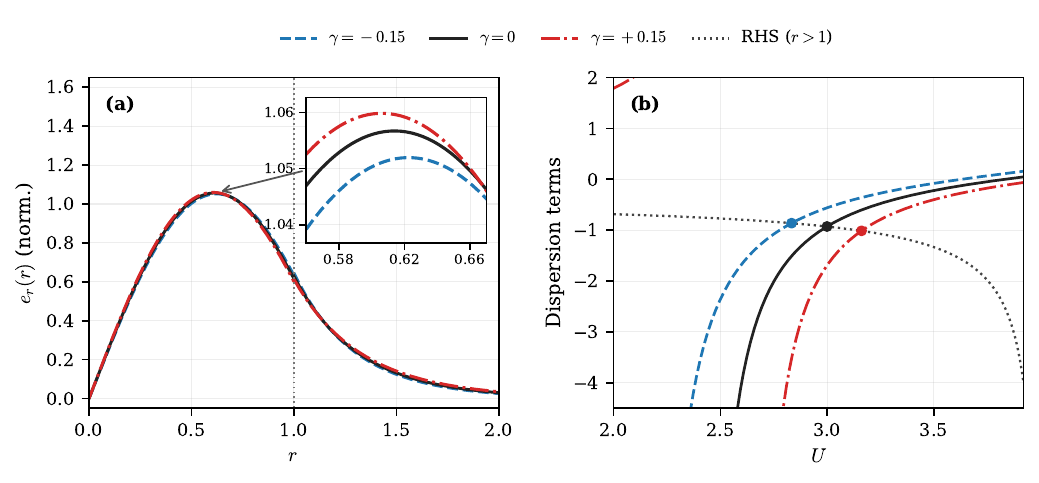}
		\caption{Fundamental $\mathrm{TM}_{01}$ mode in the reference step-index cone model ($V = 4.0$, $n_0 = 1.46$, $n_{\mathrm{cl}} = 1.445$) for $\gamma = -0.15$ (angle excess, dashed curve), $\gamma = 0$ (flat reference limit, solid curve), and $\gamma = +0.15$ (angle deficit, dash-dotted curve); exaggerated values of $|\gamma|$ are chosen for visual clarity. (a) Radial profile of the physical field $e_r(r)$ normalized by $\int_0^\infty n^2(r)|e_r(r)|^2 r\,dr = 1$ and matched across the core-cladding boundary $r = 1$ via continuity of $n^2 e_r$ and $e_z$, demonstrating linear regularity $e_r \propto r$ near $r = 0$. The inset magnifies the peak region ($0.56 \le r \le 0.67$, indicated by the arrow), resolving the small opposite shifts of the core peak in the step-index reference model for $\gamma < 0$ and $\gamma > 0$ arising from the shift of $U$. (b) Graphical solution of the characteristic equation~(\ref{eq:TM_dispersion_step}) as a function of the transverse core parameter $U$, showing the left-hand side for each $\gamma$ and the cladding right-hand side (dotted curve); filled circles mark the split $\mathrm{TM}_{01}$ roots.}
		\label{fig:step_cone_modes}
	\end{figure}

	Figure~\ref{fig:step_cone_modes} illustrates the effect of the sign of $\gamma$ on the structure of the fundamental radial mode $\mathrm{TM}_{01}$ and the position of its dispersion root in the reference model. As seen in Fig.~\ref{fig:step_cone_modes}(a), in all cases the physical component $e_r(r)$ leaves the origin linearly ($e_r \propto r$), while the inset magnifying the peak region resolves the small opposite shifts of the core maximum in the pure step-index reference model ($r_{\mathrm{peak}} \approx 0.623$ for $\gamma = -0.15$ versus $r_{\mathrm{peak}} \approx 0.606$ for $\gamma = +0.15$, driven by the shift of the root $U$), whereas in the cladding the decay constant $Q$ decreases for $\gamma > 0$ and enhances field penetration beyond $r = 1$; at $r = 1$, $e_r$ exhibits a small jump due to the continuity of $n^2 e_r$ for $n_{\mathrm{cl}} < n_0$. In Fig.~\ref{fig:step_cone_modes}(b), the graphical solution of Eq.~(\ref{eq:TM_dispersion_step}) shows the splitting of the $\mathrm{TM}_{01}$ roots on both sides of the $\gamma = 0$ reference curve, which coincides with the $\mathrm{TE}_{01}$ root in the weakly guiding limit ($n_{\mathrm{cl}} \approx n_0$).
			
	\subsection{Logarithmic Potential in \texorpdfstring{$W(r)$}{W(r)}}
	
	In the full formulation with the profile~(\ref{eq:profile_weak}), the scalar function $W(r) = \rho^2[k^2 n^2(r) - \beta^2]$ inside the core ($r_c \le r \le 1$) differs from the step-index approximation~(\ref{eq:W_step}) by a logarithmic term:
	\begin{equation}
		W(r) = U^2 + 2\gamma V_0^2 \ln r, \qquad V_0 = \rho k n_0, \qquad r_c \le r \le 1,
		\label{eq:W_full_log}
	\end{equation}
	with the logarithmic term vanishing at the outer core boundary $r = 1$ so that $W(1^-) = U^2$ matches continuously onto the step~(\ref{eq:W_step}). Although both contributions in Eq.~(\ref{eq:TM_cone}) are proportional to the same small parameter $\gamma$, they act on different spatial scales: the singular term $(1 + \gamma)^2 / r^2$ dominates as $r \to 0$ and fixes the conical index $\ell_{\mathrm{eff}} = 1 + \gamma$, whereas the term $2\gamma V_0^2 \ln r$ remains subordinate to the $1/r^2$ barrier near the axis ($r^2 |\ln r| \to 0$ as $r \to 0$) and smoothly redistributes the field on the core scale $r \sim 1$.
	
	Near the origin, retaining the term $2\gamma V_0^2 \ln r$ in Eq.~(\ref{eq:TM_cone}) does not alter the leading Friedrichs exponent $\tilde{e}_r(r) \propto r^{1 + \gamma}$: a power-series substitution shows that the first correction from the logarithmic potential is of order $\mathcal{O}(r^{3 + \gamma}\ln r)$, which upon returning to the physical amplitude $e_r(r) = r^{-\gamma}\tilde{e}_r(r)$ yields the $\mathcal{O}(r^3 \ln r)$ correction noted earlier.
	
	To estimate the shift of the spectral parameter $\rho^2 \beta^2$ relative to the reference root $\rho^2 \beta_0^2$ of the step-index model~(\ref{eq:TM_dispersion_step}), we cast Eq.~(\ref{eq:TM_cone}) as an eigenvalue problem for the radial operator on the cone and treat $\delta W(r) = 2\gamma V_0^2 \ln r$ (for $r_c \le r \le 1$, and $\delta W(r) = 0$ for $r > 1$) to first order in perturbation theory. Using the unperturbed Bessel mode~(\ref{eq:bessel_solution}) $\tilde{e}_r^{(0)}(r)$ (matched to the cladding at $r = 1$) and the integration measure $r\,dr$, we obtain
	\begin{equation}
		\rho^2\left(\beta^2 - \beta_0^2\right) \approx 2\gamma V_0^2 \, \frac{\displaystyle\int_{r_c}^{1} \left|\tilde{e}_r^{(0)}(r)\right|^2 \ln r \, r\,dr}{\displaystyle\int_{r_c}^{\infty} \left|\tilde{e}_r^{(0)}(r)\right|^2 r\,dr}.
		\label{eq:beta_shift_log}
	\end{equation}
	Since $\ln r < 0$ throughout $r_c \le r < 1$, the sign of the shift~(\ref{eq:beta_shift_log}) is strictly opposite to the sign of $\gamma$ and separates the two branches of the profile~(\ref{eq:profile_weak}). For $\gamma < 0$ (angle excess, $\ell_{\mathrm{eff}} = 1 + \gamma < 1$), we have $\gamma \ln r > 0$ and hence $\beta^2 > \beta_0^2$: the effective potential well deepens toward the axis, enhancing axial field concentration and increasing the transverse decay constant $Q$ in the cladding. Owing to the weight $|\tilde{e}_r^{(0)}(r)|^2 r \propto r^{3 + 2\gamma}$ as $r \to 0$, the contribution of the small cutoff neighborhood to the numerator of Eq.~(\ref{eq:beta_shift_log}) is suppressed as $\mathcal{O}(r_c^{4 + 2\gamma}|\ln r_c|)$, so the integral shift is weakly sensitive to the choice of $r_c \ll 1$ (even though the local profile derivative $\propto \gamma/r$ grows near $r = r_c$). Conversely, for $\gamma > 0$ (positive angle deficit, $\ell_{\mathrm{eff}} = 1 + \gamma > 1$), we have $\gamma \ln r < 0$ and hence $\beta^2 < \beta_0^2$: the logarithmic term acts as an additional repulsion from the axis, shifting the mode maximum toward $r \to 1$ and pushing the mode closer to cutoff ($Q \to 0$). Confinement of such a mode still requires a downward refractive-index step at the cladding ($n_{\mathrm{cl}} < n_0$), and as the parameter $2\gamma V_0^2$ increases, the perturbative estimate~(\ref{eq:beta_shift_log}) ceases to be sufficient and requires direct numerical integration of Eq.~(\ref{eq:TM_cone}) on $[r_c, 1]$ followed by matching at $r = 1$.
		
	\section{Conclusion}
	
	In this work, we have demonstrated a mechanism for generating an effective conical singularity in a straight cylindrical optical fiber with a flat cross-sectional geometry via the vector gradient term in Maxwell's equations. Owing to translational invariance along the $z$ axis, the transverse vector equation~(\ref{eq:transverse_vec}) is exact and closed, while the longitudinal component $e_z$ is uniquely recovered from Eq.~(\ref{eq:longitudinal_field}). In the weakly guiding regime, the squared refractive-index profile $n^2(r) = n_0^2(1 + 2\gamma\ln r)$ ($0 < |\gamma| \ll 1$, $r_c \le r \le 1$) produces a logarithmic term in the expansion of $\ln n^2(r)$, giving rise to a vector contribution of the $1/r^2$ form.
	
	The resulting effective geometry is polarization selective. Azimuthally polarized modes ($\mathrm{TE}_{0n}$) do not interact with the radial refractive-index gradient and propagate in a flat metric ($\alpha = 1$), whereas radially polarized modes ($\mathrm{TM}_{0n}$), after the amplitude rescaling $e_r(r) = r^{-\gamma}\tilde{e}_r(r)$, obey the radial Laplace equation on a cone with angle parameter $\alpha = (1 + \gamma)^{-1}$ and angle deficit $\delta = 2\pi\gamma(1 + \gamma)^{-1} \approx 2\pi\gamma$. For a refractive index decreasing away from the axis ($\gamma < 0$), an angle excess ($\delta < 0$) is realized and draws the field toward the center, whereas a central dip ($\gamma > 0$) yields an angle deficit ($\delta > 0$). For hybrid modes ($m \neq 0$), the near-axis power-law solutions split into a first branch with integer exponents $\nu_{1,2} = 1 \pm m$ (including the fundamental $\mathrm{HE}_{11}$ mode with a finite on-axis amplitude at $|m| = 1$ and the renormalized polarization ratio $c_r = \pm i(1 + \gamma)^{-1}c_\phi$) and a second branch $\nu_{3,4} = -1 - \gamma \pm \sqrt{m^2 + \gamma^2}$, whose deviation from the flat-space limit decreases for $|m| \gg 1$ due to the centrifugal barrier. In the angle-excess regime ($\gamma < 0$, $0 < \ell_{\mathrm{eff}} = 1 + \gamma < 1$), the radial operator lies in the limit-circle regime, and the Friedrichs extension selects the regular asymptotic $\tilde{e}_r(r) \sim r^{1 + \gamma}$, for which the physical field $e_r(r) \propto r$ remains finite and regular on the axis. In the reference step-index model, solutions in terms of noninteger-order Bessel functions $J_{1 + \gamma}(Ur)$ and the characteristic equation~(\ref{eq:TM_dispersion_step}) are obtained, on top of which the logarithmic term $2\gamma V_0^2 \ln r$ in the scalar function $W(r)$ is treated perturbatively, yielding the shift~(\ref{eq:beta_shift_log}) with sign opposite to that of $\gamma$.
	
	From an applied standpoint, the polarization selectivity of the conical metric ($\ell_{\mathrm{eff}} = 1$ for $\mathrm{TE}_{0n}$ versus $\ell_{\mathrm{eff}} = 1 + \gamma$ for $\mathrm{TM}_{0n}$) lifts the degeneracy within the $\mathrm{LP}_{11}$ mode group and introduces a phase mismatch $\Delta\beta \propto \gamma$ that suppresses mixing of cylindrical vector beams. The shift in the Bessel-function order~(\ref{eq:bessel_solution}) and the correction~(\ref{eq:beta_shift_log}) also separate the cutoff thresholds of the $\mathrm{TE}_{01}$ and $\mathrm{TM}_{01}$ modes, making it possible for $\gamma < 0$ to open a spectral window in which only the radially polarized mode is guided. Moreover, the sign of $\gamma$ controls radial field localization (enhancing axial concentration for $\gamma < 0$ or shifting the maximum toward the core boundary for $\gamma > 0$ with a confining index step $n_{\mathrm{cl}} < n_0$), while the $m$ dependence of the exponents $\nu_{3,4}$ provides an additional parameter for tuning differential mode delay. Graded-index fibers with a modified axial region thus allow one to model the spectral properties of conical spaces without physically curving the waveguide geometry.
		
	\appendix
	
	\section{Detailed Derivation of Differential Operators in the Polar Basis}
	\label{app:polar_derivations}
	\subsection{Differentiation of Polar Unit Vectors and the Vector Laplacian}
	
	In polar coordinates $(r, \phi)$, the unit basis vectors $\hat{\mathbf{r}}$ and $\hat{\boldsymbol{\phi}}$ are expressed in terms of the constant Cartesian unit vectors $\hat{\mathbf{x}}$ and $\hat{\mathbf{y}}$ as
	\begin{equation}
		\hat{\mathbf{r}}(\phi) = \cos\phi\,\hat{\mathbf{x}} + \sin\phi\,\hat{\mathbf{y}},
		\label{eq:app_r_hat}
	\end{equation}
	\begin{equation}
		\hat{\boldsymbol{\phi}}(\phi) = -\sin\phi\,\hat{\mathbf{x}} + \cos\phi\,\hat{\mathbf{y}}.
		\label{eq:app_phi_hat}
	\end{equation}
	Since $\partial_\phi \hat{\mathbf{x}} = \partial_\phi \hat{\mathbf{y}} = 0$, differentiating the polar unit vectors with respect to $\phi$ yields
	\begin{equation}
		\frac{\partial \hat{\mathbf{r}}}{\partial \phi} = -\sin\phi\,\hat{\mathbf{x}} + \cos\phi\,\hat{\mathbf{y}} = \hat{\boldsymbol{\phi}}, \qquad
		\frac{\partial \hat{\boldsymbol{\phi}}}{\partial \phi} = -\cos\phi\,\hat{\mathbf{x}} - \sin\phi\,\hat{\mathbf{y}} = -\hat{\mathbf{r}}.
	\end{equation}
	Differentiating a second time gives
	\begin{equation}
		\frac{\partial^2 \hat{\mathbf{r}}}{\partial \phi^2} = -\hat{\mathbf{r}}, \qquad \frac{\partial^2 \hat{\boldsymbol{\phi}}}{\partial \phi^2} = -\hat{\boldsymbol{\phi}}.
		\label{eq:app_second_derivs}
	\end{equation}
	
	We now apply the full two-dimensional Laplace operator $\nabla_\perp^2 = \partial_r^2 + r^{-1}\partial_r + r^{-2}\partial_\phi^2$ to an arbitrary vector field $\mathbf{e}_\perp(r, \phi) = \left[ e_r(r)\hat{\mathbf{r}}(\phi) + e_\phi(r)\hat{\boldsymbol{\phi}}(\phi) \right] e^{im\phi}$. Applying the Leibniz rule in the angular variable $\phi$ together with Eq.~(\ref{eq:app_second_derivs}), we obtain
	\begin{equation}
		\frac{\partial^2}{\partial \phi^2}\left( e_r \hat{\mathbf{r}} e^{im\phi} \right) = e_r e^{im\phi} \left[ -m^2 \hat{\mathbf{r}} + 2im\hat{\boldsymbol{\phi}} - \hat{\mathbf{r}} \right],
	\end{equation}
	\begin{equation}
		\frac{\partial^2}{\partial \phi^2}\left( e_\phi \hat{\boldsymbol{\phi}} e^{im\phi} \right) = e_\phi e^{im\phi} \left[ -m^2 \hat{\boldsymbol{\phi}} - 2im\hat{\mathbf{r}} - \hat{\boldsymbol{\phi}} \right].
	\end{equation}
	Consequently, the vector Laplacian in the polar basis takes the form
	\begin{equation}
		\begin{split}
			\nabla_\perp^2 \mathbf{e}_\perp &= \left( \frac{d^2 e_r}{dr^2} + \frac{1}{r}\frac{d e_r}{dr} - \frac{m^2 + 1}{r^2}e_r - \frac{2im}{r^2}e_\phi \right) e^{im\phi}\hat{\mathbf{r}} \\
			&\quad + \left( \frac{d^2 e_\phi}{dr^2} + \frac{1}{r}\frac{d e_\phi}{dr} - \frac{m^2 + 1}{r^2}e_\phi + \frac{2im}{r^2}e_r \right) e^{im\phi}\hat{\boldsymbol{\phi}}.
		\end{split}
		\label{eq:app_vec_laplacian}
	\end{equation}
	It follows that even at $m = 0$, the curvature of the polar coordinate lines retains the centrifugal term $-1/r^2$ in both polarization components.
	
	\subsection{Evaluation of the Gradient Vector Correction}
	
	The gradient operator in polar coordinates reads $\nabla_\perp \Psi = (\partial_r \Psi)\hat{\mathbf{r}} + r^{-1}(\partial_\phi \Psi)\hat{\boldsymbol{\phi}}$. For the scalar function $\Psi(r, \phi) = \mathbf{e}_\perp \cdot \nabla_\perp \ln n^2(r)$, using Eq.~(\ref{eq:grad_ln_n}) and the orthonormality of the polar basis ($\hat{\mathbf{r}}\cdot\hat{\mathbf{r}} = 1$, $\hat{\boldsymbol{\phi}}\cdot\hat{\mathbf{r}} = 0$), we find
	\begin{equation}
		\Psi(r, \phi) = \frac{2\gamma}{r} e_r(r) e^{im\phi}.
	\end{equation}
	Evaluating the partial derivatives with respect to $r$ and $\phi$ yields
	\begin{equation}
		\frac{\partial \Psi}{\partial r} = 2\gamma \left( \frac{1}{r}\frac{d e_r}{dr} - \frac{1}{r^2} e_r \right) e^{im\phi},
		\label{eq:app_grad_r}
	\end{equation}
	\begin{equation}
		\frac{1}{r}\frac{\partial \Psi}{\partial \phi} = \frac{2im\gamma}{r^2} e_r e^{im\phi}.
		\label{eq:app_grad_phi}
	\end{equation}
	Combining Eqs.~(\ref{eq:app_vec_laplacian}), (\ref{eq:app_grad_r}), and~(\ref{eq:app_grad_phi}) in Eq.~(\ref{eq:transverse_vec}) leads to the coupled system~(\ref{eq:hybrid_matrix_eq}) for $e_r(r)$ and $e_\phi(r)$. For $m = 0$, all cross terms proportional to $im$ vanish identically, and the system decouples into the independent equations~(\ref{eq:TE_mode}) and~(\ref{eq:TM_raw}) for the transverse components of the $\mathrm{TE}_{0n}$ and $\mathrm{TM}_{0n}$ modes.
	
	\subsection{Assembly of the Matrices \texorpdfstring{$\hat{A}$}{A} and \texorpdfstring{$\hat{B}_m$}{B\_m}}
	\label{app:matrices_assembly}
	
	Adding the components of Eq.~(\ref{eq:app_vec_laplacian}) to Eqs.~(\ref{eq:app_grad_r})--(\ref{eq:app_grad_phi}), including the scalar term $W(r)\mathbf{e}_\perp$, and canceling the common factor $e^{im\phi}$, we obtain the componentwise system
	\begin{align}
		\frac{d^2 e_r}{dr^2} + \frac{1 + 2\gamma}{r}\frac{d e_r}{dr} - \frac{m^2 + 1 + 2\gamma}{r^2}e_r - \frac{2im}{r^2}e_\phi + W(r)e_r &= 0, \\
		\frac{d^2 e_\phi}{dr^2} + \frac{1}{r}\frac{d e_\phi}{dr} + \frac{2im(1 + \gamma)}{r^2}e_r - \frac{m^2 + 1}{r^2}e_\phi + W(r)e_\phi &= 0.
	\end{align}
	Rewriting this system in the matrix form~(\ref{eq:hybrid_matrix_eq}) for $\mathbf{u}(r) = (e_r(r), e_\phi(r))^T$, factoring out the minus sign in front of $\hat{B}_m/r^2$ reverses the signs of all $1/r^2$ coefficients and yields the matrices~(\ref{eq:matrices_AB}). The non-Hermiticity of the off-diagonal block of $\hat{B}_m$ for $\gamma \neq 0$ (whose entry ratio is $-(1 + \gamma)$ instead of $-1$) reflects the asymmetry between radial and azimuthal polarizations introduced by the radial refractive-index gradient.
			
	\section{Geometry of the Conical Singularity and Conformal Representation}
	\label{app:conical_geometry}
	
	\subsection{Metric Tensor and Laplace--Beltrami Operator on a Cone}
	
	Consider a two-dimensional surface with a conical singularity at the apex $r = 0$, parameterized by the geodesic radial coordinate $r \geq 0$ and the angular coordinate $\phi \in [0, 2\pi)$. The line element (metric) of this surface has the form
	\begin{equation}
		ds^2 = dr^2 + \alpha^2 r^2 d\phi^2,
		\label{eq:app_cone_metric}
	\end{equation}
	where the parameter $\alpha > 0$ sets the total angle around the apex, $\Theta_{\mathrm{cone}} = 2\pi\alpha$. At $\alpha = 1$, the metric~(\ref{eq:app_cone_metric}) reduces to the Euclidean plane. For $0 < \alpha < 1$, it describes a standard cone with angle deficit $\delta = 2\pi(1 - \alpha) > 0$, whereas for $\alpha > 1$ it describes a saddle-like conical surface with angle excess ($\delta < 0$).
	
	The components of the metric tensor $g_{ij}$ in coordinates $(r, \phi)$ and the square root of its determinant are
	\begin{equation}
		g_{ij} = \begin{pmatrix} 1 & 0 \\ 0 & \alpha^2 r^2 \end{pmatrix}, \qquad \sqrt{g} = \alpha r,
		\label{eq:app_metric_tensor}
	\end{equation}
	so the invariant surface area element is $dA = \sqrt{g}\,dr\,d\phi = \alpha r\,dr\,d\phi$. Everywhere away from the apex ($r > 0$), the Gaussian curvature vanishes identically: the space is locally flat, and all curvature is concentrated at the origin as a two-dimensional delta function, $K(\mathbf{r}) = 2\pi(1-\alpha)\alpha^{-1}\delta^{(2)}(\mathbf{r})$.
	
	The geometric Laplace--Beltrami operator $\Delta_g \Psi = g^{-1/2}\partial_i(\sqrt{g}g^{ij}\partial_j \Psi)$ for the metric~(\ref{eq:app_cone_metric}) takes the form
	\begin{equation}
		\Delta_g = \frac{\partial^2}{\partial r^2} + \frac{1}{r}\frac{\partial}{\partial r} + \frac{1}{\alpha^2 r^2}\frac{\partial^2}{\partial \phi^2}.
		\label{eq:app_laplace_beltrami}
	\end{equation}
	After separating the angular variable, $\Psi_m(r, \phi) = R_m(r)e^{im\phi}$ ($m \in \mathbb{Z}$), the effective centrifugal barrier $-m^2/(\alpha^2 r^2)$ reproduces the shift of the orbital index obtained in the main text for the radial and hybrid fiber modes due to the vector gradient term.
	
	\subsection{Complex Coordinate and Conformal Form of the Metric}
	
	For comparison with the complex representation of a flat waveguide, we introduce the conformal complex coordinate
	\begin{equation}
		z = r^{1/\alpha} e^{i\phi}, \qquad \bar{z} = r^{1/\alpha} e^{-i\phi},
		\label{eq:app_complex_z}
	\end{equation}
	whose modulus is related to the geodesic radius by $\zeta = |z| = r^{1/\alpha}$ ($r = |z|^\alpha$). Computing the differentials $dr = \alpha \zeta^{\alpha-1} d\zeta$ and $dz\,d\bar{z} = d\zeta^2 + \zeta^2 d\phi^2$ casts the metric~(\ref{eq:app_cone_metric}) into conformally flat form:
	\begin{equation}
		ds^2 = \Omega^2(z, \bar{z})\,dz\,d\bar{z}, \qquad \Omega^2(z, \bar{z}) = \alpha^2 |z|^{2\alpha - 2}.
		\label{eq:app_conformal_metric}
	\end{equation}
	In terms of the complex derivatives $\partial_z = (\partial_x - i\partial_y)/2$ and $\partial_{\bar{z}} = (\partial_x + i\partial_y)/2$, the Laplace--Beltrami operator~(\ref{eq:app_laplace_beltrami}) reads
	\begin{equation}
		\Delta_g = \frac{4}{\alpha^2} |z|^{2(1 - \alpha)} \partial_z \partial_{\bar{z}}.
		\label{eq:app_laplace_complex}
	\end{equation}
	For $\alpha \neq 1$, the conformal factor $\Omega^2(z, \bar{z})$ either vanishes or diverges at the origin $z = 0$, reflecting the fact that the conical singularity cannot be removed by a smooth coordinate transformation in a neighborhood of the apex.
	
	\subsection{Gradient-Energy Finiteness Criterion}
	
	Within the Friedrichs extension, physically admissible eigenfunctions belong to the form domain of the kinetic energy (the Dirichlet integral), requiring finiteness of the integrated squared gradient over a small neighborhood $\mathcal{U}$ of the apex~\cite{Cheeger1983,ReedSimon}:
	\begin{equation}
		\int_{\mathcal{U}} |\nabla \Psi|_g^2\, dA = \alpha \int_0^\varepsilon \left( |R'_m(r)|^2 + \frac{\nu^2}{r^2}|R_m(r)|^2 \right) r\,dr < \infty,
		\label{eq:app_dirichlet_form}
	\end{equation}
	where $\nu = |m|/\alpha$. For a power-law asymptotic $R_m(r) \sim r^s$, the integrand in Eq.~(\ref{eq:app_dirichlet_form}) scales as $r^{2s - 1}$, so convergence as $r \to 0$ requires the strict inequality $s > 0$ (and at $\nu = 0$, the logarithmic branch $R_0(r) \sim \ln r$ is excluded because $\int_0^\varepsilon r^{-1}\,dr = \infty$). Finiteness of the transverse field energy therefore uniquely selects the regular branch $R_m(r) \sim r^\nu$ as $r \to 0$ (in particular, for $\mathrm{TM}_{0n}$ modes with $\nu = \ell_{\mathrm{eff}} = 1 + \gamma$, it rules out the $L^2$-normalizable branch $r^{-\ell_{\mathrm{eff}}}$ when $0 < \ell_{\mathrm{eff}} < 1$).

\end{document}